\documentclass[lettersize,journal]{IEEEtran}

\usepackage{amsmath,amsfonts}
\usepackage{array}
\usepackage{textcomp}
\usepackage{stfloats}
\usepackage{url}
\usepackage{verbatim}
\usepackage{graphicx}
\usepackage{color}
\usepackage{cite}
\usepackage{mciteplus}
\usepackage{cuted}
\usepackage{caption}
\usepackage{subcaption}
\usepackage[font=scriptsize]{caption}
\usepackage{setspace}
\usepackage{fancyhdr}

\usepackage{amsmath,amssymb,amsfonts}
\usepackage{amssymb}
\usepackage{amsthm}

\usepackage{csquotes}
\usepackage{amsmath}
\usepackage{amsmath, amssymb, amsthm, bm}

\DeclareMathOperator*{\argmin}{arg\,min}

\newtheorem{corollary}{Corollary}
\newtheorem{proposition}{Proposition}

\newtheorem{remark}{Remark}
\newtheorem{theorem}{Theorem}
\usepackage{hyperref}
\usepackage{float}
\usepackage{multirow}

\usepackage{mathtools}
\usepackage{amsfonts}
\usepackage{amssymb}
\usepackage{color}
\usepackage{array}
\usepackage{fixltx2e}
\usepackage{stfloats}
\usepackage{url}
\usepackage{amsmath, amsthm, amssymb}

\usepackage{booktabs}
\usepackage{varwidth}
\usepackage[table,xcdraw]{xcolor}

\usepackage{color}

\usepackage{pifont}
\begin{document}

\title{Outage Analysis of Multiuser FAS--NOMA With Spatially Correlated Ports and Practical Impairments}

\author{Azza Adam, Mahmoud~Aldababsa, and Khalid~Yahya%
}

\maketitle
\begin{abstract}
Fluid antenna systems (FASs) improve link reliability by selecting a favorable port within a compact spatial region using a single radio-frequency chain. This paper analyzes the outage performance of multiuser downlink non-orthogonal multiple access (NOMA) in which each user employs an FAS with spatially correlated Rayleigh-fading ports. We first consider ideal operation with perfect port selection and successive interference cancellation (SIC). We derive an exact multidimensional integral for the cumulative distribution function (CDF) of the selected port gain and develop a calibrated Gaussian-copula approximation. The outage analysis accounts for every decoding stage required by each user and establishes the corresponding feasibility conditions. At high signal-to-noise ratios, the diversity order equals the number of ports when the spatial covariance matrix is nonsingular, and spatial correlation affects the asymptotic outage coefficient. We then extend the analysis to practical impairments, including channel-estimation errors during port selection, feedback delay (FBD), residual SIC, and data-phase channel-estimation errors (CEEs). In isolation, fixed port-selection errors or FBD reduce the diversity order to one. With ideal port selection, residual SIC increases outage while preserving the ideal diversity order when all required decoding stages remain feasible. A fixed nonzero data-phase estimation error
produces an outage floor. Monte Carlo simulations corroborate the CDF-integral predictions, and numerical results show that expanding the port region or increasing the number of candidate ports reduces outage for the configurations studied.
\end{abstract}


\section{Introduction}
\label{sec:introduction}
%% Paragraph for FAS motivation
The evolution toward sixth-generation (6G) wireless networks requires advanced technologies capable of supporting extremely high data rates, ultra-reliable communication, and massive connectivity \cite{9144301}. Within this context, the fluid antenna system (FAS) has emerged as a promising solution, owing to its ability to dynamically reconfigure its physical structure in response to the wireless propagation environment \cite{10130117,9264694}. Unlike conventional fixed antenna systems, an FAS employs a conductive or dielectric fluidic radiator whose position can be software-controlled within a predefined spatial region \cite{9770295}. By intelligently selecting the optimal antenna port from a set of candidate locations, the FAS can exploit spatial channel fluctuations to enhance the desired channel gain, suppress interference, and improve overall communication performance \cite{wong2022brucelee}. 

%% Paragraph for NOMA motivation
Non-orthogonal multiple access (NOMA) has been widely recognized as a key enabling technology for 6G networks, as it allows multiple users to share the same time--frequency resources through power-domain multiplexing \cite{7842433,7676258}. In contrast to conventional orthogonal multiple access (OMA) schemes, NOMA enhances spectral efficiency by simultaneously serving users with heterogeneous channel conditions. At the same time, successive interference cancellation (SIC) techniques facilitate reliable signal separation at the receiver \cite{Aldababsa2018NOMA}. 

The combination of FASs and NOMA has recently emerged as a promising approach for addressing the stringent performance requirements of future wireless networks. By integrating the spatial adaptability of FAS with the spectral efficiency benefits of NOMA, this framework enables more effective exploitation of channel variations while supporting simultaneous multi-user transmission. Early investigations demonstrated that FAS--NOMA can significantly extend communication range and enhance link reliability, particularly in millimeter-wave scenarios \cite{2023FASNOMA_10167904}. Subsequent analytical studies quantified the reliability gains of FAS--NOMA systems in short-packet communications by deriving exact and asymptotic expressions for the block error rate \cite{2024FASNOMA}. Beyond reliability, the performance advantages of FAS have also been shown to persist across both OMA and NOMA schemes, yielding notable sum-rate improvements even in the absence of channel state information at the transmitter \cite{2024ASNOMA_10318134}.
More recently, attention has shifted toward energy-constrained and wireless-powered networks, where the flexibility of fluid antennas can be leveraged to improve both information and energy transfer. In this context, closed-form outage probability expressions were derived for wireless-powered FAS--NOMA systems in \cite{2024FASNOMA_10770357}, providing insights into their performance under practical fading conditions. The integration of FAS--NOMA into mobile edge computing architectures was further explored in \cite{2025FASNOMA}, where fluid antenna–equipped Internet of Things (IoT) devices harvest energy and offload computation tasks using NOMA, resulting in substantial reductions in computation delay through joint optimization. In uplink scenarios, the impact of imperfect SIC was examined in \cite{2025FASNOMA_11106811}, demonstrating that adaptive antenna positioning can effectively mitigate SIC errors and improve sum-rate performance. Additional refinements and extensions of the FAS--NOMA paradigm have been reported in \cite{2025FASNOMA_11279952}, while the work in \cite{2026FASNOMA_11244222} investigated an FAS-enabled wireless-powered communication network in which multiple devices harvest downlink energy and transmit uplink information using NOMA. These contributions collectively highlight the growing interest in FAS--NOMA systems and their potential to enhance reliability, spectral efficiency, and energy utilization in next-generation wireless networks.

Despite the growing literature on FAS-assisted NOMA, a unified outage analysis for a multiuser downlink remains needed when antenna-port correlation and receiver impairments are considered together. Practical channel estimation error (CEE) and feedback delay (FBD) models have previously been investigated for antenna-selection-assisted cooperative multiple-input multiple-output (MIMO) NOMA systems in \cite{Aldababsa2022Unified}; however, directly transferring independent-branch error models to an FAS would neglect the spatial covariance among its ports. Port selection depends on the joint distribution of the channel gains across a compact spatial region; treating these gains as independent can therefore misrepresent the achievable reliability and diversity gains. In a multiuser NOMA system, the effect of port selection also depends on each user's decoding requirements and the interference from other users' signals. CEEs and FBD may cause the selected port to differ from the port with the strongest instantaneous channel, while imperfect SIC leaves residual interference during decoding. Assessing these effects jointly is essential to determine when FAS provides a meaningful advantage over fixed-antenna NOMA.

Motivated by these considerations, this paper investigates the outage performance of a multiuser FAS-assisted downlink NOMA system. The main contributions of this work are summarized as follows:
\begin{itemize}
    \item We develop a unified outage probability (OP) analysis for a multiuser FAS-assisted downlink NOMA system, explicitly accounting for the complete set of SIC decoding requirements at every user.

    \item We characterize spatially correlated FAS channels using two clearly distinguished models: an exact physical correlated-Rayleigh model based on jointly complex-Gaussian port coefficients and a tractable calibrated Gaussian-copula approximation. The copula retains the exponential marginal gains and uses a positive-definite latent dependence template fitted to the physical selected-gain cumulative distribution function (CDF) over the intended operating range.

    \item For the physical correlated-Rayleigh model, we derive the exact distribution of the selected port gain, the corresponding NOMA OP, and its high signal-to-noise ratio (SNR) approximation. When the port covariance matrix is nonsingular, the diversity order equals the number of candidate ports at each user. Spatial correlation affects the asymptotic outage coefficient through the determinant of the port covariance matrix.

    \item We extend the analysis to port-selection CEEs, FBD, data-phase CEEs, and imperfect SIC. A conditional complex-Gaussian representation is derived for the true channel gain at the port selected using imperfect or outdated channel information.

    \item We establish explicit SIC feasibility conditions and characterize the distinct asymptotic effects of the practical impairments. Port-selection errors and FBD reduce the diversity order to one without producing an SNR-independent outage floor; feasible residual SIC changes the outage coefficient while preserving the physical-model diversity order; and a fixed data-phase CEE term produces a nonzero outage floor.

    \item Numerical results validate the derived expressions and quantify the effects of the number of FAS ports, spatial aperture, port correlation, NOMA power allocation, CEEs, FBD, and residual SIC.
\end{itemize}

\textit{Notation:}
Scalars, column vectors, and matrices are denoted by italic letters,
boldface lowercase letters, and boldface uppercase letters, respectively.
The operators $(\cdot)^{\mathsf T}$, $(\cdot)^{*}$, and
$(\cdot)^{\mathsf H}$ denote transpose, complex conjugation, and Hermitian
transpose, respectively. The symbols $\mathbb E[\cdot]$, $\Pr(\cdot)$,
$\det(\cdot)$, $\operatorname{Corr}(\cdot,\cdot)$, and
$\operatorname{diag}(\cdot)$ denote expectation, probability, determinant,
correlation coefficient, and diagonalization, respectively.
$\mathbf I_N$ and $\mathbf 0$ denote the $N\times N$ identity matrix and an
all-zero vector or matrix of the required dimension.
$\mathcal{CN}(\boldsymbol\mu,\mathbf C)$ denotes a proper complex-Gaussian
distribution with mean $\boldsymbol\mu$ and covariance $\mathbf C$, whereas
$F_X(\cdot)$ denotes the CDF of the random variable $X$.
The notation $\mathbf C\succ\mathbf0$ means that $\mathbf C$ is Hermitian
positive definite, and $|\cdot|$ denotes the magnitude of a scalar.
The integers $k$ and $j$ index users and SIC decoding stages, respectively,
and user indices follow the fixed long-term SIC order. The principal system
parameters are the number of FAS ports $N_k$, spatial covariance
$\mathbf C_k$, average channel-power gain $\beta_k$, power coefficient $p_k$,
average transmit SNR $\gamma$, and decoding threshold
$\tau_k=2^{R_k^{\mathrm{th}}}-1$. The parameters $\nu_k$, $a_k$, $\delta_k$,
and $\epsilon_k$ quantify port-selection CEE, temporal aging, residual SIC,
and data-phase estimation interference, respectively. The symbols $\xi_k$
and $v_k$ denote the copula calibration coefficient and the conditional
selected-channel variance, respectively.

 \textit{Paper organization:}
Section~\ref{sec:system_model} presents the system model, including the
base station (BS), additive white Gaussian noise (AWGN), and
signal-to-interference-plus-noise ratio (SINR).
Section~\ref{sec:performance} derives the ideal OP and high-SNR results.
Section~\ref{sec:impairments} extends the analysis to practical impairments.
Section~\ref{sec:numerical} presents the numerical results, and
Section~\ref{sec:conclusion} concludes the paper.

\section{System Model}
\label{sec:system_model}
\label{System Model}
%system definition
This work considers an FAS--assisted downlink NOMA communication system in which a single-antenna BS serves $K$ users, indexed by $k \in \{1,2,\ldots,K\}$. The $k$-th user is equipped with an FAS that enables dynamic antenna port selection within a predefined spatial region. Specifically, the planar FAS is composed of $N_k = N_k^{(x)} N_k^{(y)}$ antenna ports uniformly distributed over a two-dimensional region of size $W_k^{(x)}\lambda \times W_k^{(y)}\lambda$, where $\lambda$ denotes the carrier wavelength. Let $n_k \in \{1,\ldots,N_k\}$ denote the antenna port index at the $k$-th user. A mapping function $n_k \leftrightarrow (n_k^{(x)}, n_k^{(y)})$ is assumed to associate the one-dimensional antenna index with the corresponding two-dimensional grid coordinates. Due to the close spacing between antenna ports, the channel coefficients associated with different ports exhibit spatial correlation. Based on Jakes' model, the spatial correlation between ports $n_k$ and $\tilde{n}_k$ at the $k$-th user is modeled as \cite{2024FASNOMA_10770357}
\begin{equation}\label{correlation}
\begin{aligned}
\rho_{n_k,\tilde n_k}
=
J_0\!\Bigg(
2\pi
\sqrt{
\sum_{\zeta\in\{x,y\}}
\left(
\frac{(n_k^{(\zeta)}-\tilde n_k^{(\zeta)})W_k^{(\zeta)}}
     {N_k^{(\zeta)}-1}
\right)^{\!2}
}
\Bigg),
\end{aligned}
\end{equation}
where $J_0(\cdot)$ denotes the zeroth-order Bessel function of the first kind.
If $N_k^{(\zeta)}=1$ for either dimension, the corresponding normalized
displacement in \eqref{correlation} is defined as zero.

The channel between the BS and the $n_k$-th antenna port of $k$-th user is denoted by $h_{k,n_k}$ and is modeled as
\begin{equation}\label{eq:channel_coefficient}
h_{k,n_k} = \sqrt{\beta_k}\, g_{k,n_k},
\end{equation}
where $\beta_k = d_k^{-\alpha}$ represents the large-scale path loss, with $d_k$ being the distance between the BS and $k$-th user and $\alpha$ the path-loss exponent \cite{Rappaport2002}. Let $\mathbf g_k=[g_{k,1},\ldots,g_{k,N_k}]^{\mathsf T}$. The physical correlated-Rayleigh model is
\begin{equation}\label{physical_channel_model}
\mathbf g_k\sim\mathcal{CN}(\mathbf 0,\mathbf C_k),\qquad
[\mathbf C_k]_{n_k,\tilde n_k}=\rho_{n_k,\tilde n_k},
\end{equation}
where $\mathbf C_k\succ\mathbf 0$ is the complex-channel covariance matrix generated by \eqref{correlation}. Because $[\mathbf C_k]_{n_k,n_k}=1$, every marginal coefficient satisfies $g_{k,n_k}\sim\mathcal{CN}(0,1)$ \cite{Goldsmith2005}; moreover, the corresponding power gains obey $\operatorname{Corr}(|g_{k,n_k}|^2,|g_{k,\tilde n_k}|^2)=|\rho_{n_k,\tilde n_k}|^2$.

The BS transmits a superposed NOMA signal given by \cite{Aldababsa2018NOMA}
\begin{equation}\label{x}
x = \sum_{k=1}^{K} \sqrt{p_k P}\, s_k,
\end{equation}
where $P$ denotes the total transmit power, $p_k$ is the power allocation coefficient for $k$-th user satisfying $\sum_{k=1}^{K} p_k = 1$, and $s_k$ is the information-bearing symbol intended for $k$-th user with $\mathbb{E}[|s_k|^2]=1$.

The received signal at the $n_k$-th port of $k$-th user is expressed as
\begin{equation}\label{k,n_k}
y_{k,n_k}
=
h_{k,n_k}x + z_{k,n_k},
\end{equation}
where $z_{k,n_k}\sim\mathcal{CN}(0,\sigma^2)$ denotes AWGN.
Each FAS-equipped user activates a single antenna port that maximizes the channel gain, i.e.,
\begin{equation}\label{eq:selected_port}
n_k^\star = \arg\max_{n_k\in\{1,\ldots,N_k\}} |h_{k,n_k}|^2.
\end{equation}
Accordingly, the channel gain associated with the activated antenna port of the $k$-th user is defined as
\begin{equation}\label{h_k_max}
h_k = \max_{n_k} |h_{k,n_k}|^2.
\end{equation}
Following the NOMA principle, the user indices specify a fixed SIC decoding order, chosen from long-term channel information, with user $K$ assigned the strongest long-term channel condition. Accordingly, user $k$ decodes and cancels the messages of users $1,\ldots,k-1$ before decoding its own message, while user $1$ directly decodes its signal by treating interference as noise \cite{Aldababsa2018NOMA}.
Accordingly, the instantaneous SINR for decoding the signal of $j$-th user at $k$-th user, with $k \ge j$, is given by \cite{Aldababsa2018NOMA}
\begin{equation}\label{eq:ideal_sinr}
\mathrm{SINR}_{k\rightarrow j}
=
\frac{p_j \gamma h_{k}}{
\gamma \sum\limits_{i=j+1}^{K} p_i h_{k} + 1
},
\end{equation}
where $\gamma = \frac{P}{\sigma^2}$ is defined as the average SNR.
At the final decoding stage for user $K$, the interference sum in \eqref{eq:ideal_sinr} is empty, giving an instantaneous SNR of $p_K\gamma h_K$.

\section{Performance Analysis}
\label{sec:performance}
This section first derives the selected-gain distribution under the exact
physical correlated-Rayleigh model and then develops a calibrated
Gaussian-copula approximation. The corresponding outage expressions are
established, followed by the physical-model high-SNR analysis and a
clarification of why that asymptotic law does not apply to the copula
surrogate.
\subsection{CDF Analysis}
\begin{theorem}
\label{thm:FAS_CDF}
The CDF of the channel gain associated with the activated antenna port of the $k$-th user is given by
\begin{equation}\label{corr_CDF}
F_{h_k}(x)=\frac{1}{\pi^{N_k}\det(\mathbf C_k)}
\int_{\mathcal D_k(x)}
\exp\!\left(-\mathbf z^{\mathsf H}\mathbf C_k^{-1}\mathbf z\right)
\,\mathrm d^{2N_k}\mathbf z,
\end{equation}
where
\begin{equation}
\mathcal D_k(x)=\left\{\mathbf z\in\mathbb C^{N_k}:|z_n|^2\leq\frac{x}{\beta_k},\ n=1,\ldots,N_k\right\}.
\end{equation}
\end{theorem}

\begin{proof}
For convenience of presentation, we define the instantaneous channel gain at the $n_k$-th antenna port as
\begin{equation}
X_{k,n_k}\triangleq |h_{k,n_k}|^2.
\end{equation}
Since from \eqref{eq:channel_coefficient}, $h_{k,n_k}=\sqrt{\beta_k}\,g_{k,n_k}$ with  $g_{k,n_k}\sim\mathcal{CN}(0,1)$, it follows that $X_{k,n_k}$ is exponentially
distributed with mean $\beta_k$, and its CDF is given by \cite{Goldsmith2005}
\begin{equation}\label{eq:marginal_gain_cdf}
F_{X_{k,n_k}}(x)
=
1-\exp\!\left(-\frac{x}{\beta_k}\right).
\end{equation}
Under \eqref{physical_channel_model}, the joint density of $\mathbf g_k$ is
\begin{equation}\label{joint_pdf_gk}
f_{\mathbf g_k}(\mathbf z)=
\frac{\exp\!\left(-\mathbf z^{\mathsf H}\mathbf C_k^{-1}\mathbf z\right)}
{\pi^{N_k}\det(\mathbf C_k)}.
\end{equation}
The CDF of the channel gain associated with the activated antenna port of the $k$-th user is therefore
\begin{align}\label{hkn}
F_{h_k}(x)
&=
\Pr\!\left(
\max_{n_k} X_{k,n_k} \le x
\right) \nonumber\\
&=
\Pr\!\left(
X_{k,1}\le x,\ldots,X_{k,N_k}\le x
\right)\nonumber\\
&=\int_{\mathcal D_k(x)}f_{\mathbf g_k}(\mathbf z)
\,\mathrm d^{2N_k}\mathbf z.
\end{align}
Substituting \eqref{joint_pdf_gk} into \eqref{hkn} gives \eqref{corr_CDF}, which completes the proof.
\end{proof}

The exact integral in \eqref{corr_CDF} can be costly when $N_k$ is large.
We therefore also adopt a calibrated Gaussian-copula approximation for the
correlated power gains \cite{10678877}. It preserves the exponential marginal
distribution in \eqref{eq:marginal_gain_cdf} and introduces dependence through
a latent standard-normal vector. To retain a parsimonious spatial-dependence
template and guarantee positive definiteness, its latent correlation matrix
is parameterized as
\begin{equation}\label{calibrated_copula_matrix}
\mathbf R_{c,k}(\xi_k)
=\mathbf I_{N_k}+\xi_k\bigl(\mathbf C_k-\mathbf I_{N_k}\bigr),
\qquad 0\leq \xi_k\leq1.
\end{equation}
Because \eqref{calibrated_copula_matrix} is a convex combination of
$\mathbf I_{N_k}$ and $\mathbf C_k$, it is positive definite whenever
$\mathbf C_k\succ\mathbf0$. Let $\{a_{k,\ell}\}_{\ell=1}^{L_c}$ be a set of
normalized calibration thresholds spanning the intended range of
$x/\beta_k$, and define
\begin{equation}\label{physical_normalized_cdf}
F_k^{\rm phy}(a)
=\frac{1}{\pi^{N_k}\det(\mathbf C_k)}
\int_{|z_n|^2\leq a}
e^{-\mathbf z^{\mathsf H}\mathbf C_k^{-1}\mathbf z}
\,\mathrm d^{2N_k}\mathbf z.
\end{equation}
Define the logarithmic residual
\begin{equation}\label{copula_calibration}
\begin{aligned}
\Delta_{k,\ell}(\xi)
={}&
\log_{10}\!\bigl(\max\{\widetilde F_k(a_{k,\ell};\xi),\eta\}\bigr)
\\[-1mm]
&-\log_{10}\!\bigl(\max\{F_k^{\rm phy}(a_{k,\ell}),\eta\}\bigr).
\end{aligned}
\end{equation}
The calibration coefficient is obtained once for each geometry as
\begin{equation}\label{copula_calibration_optimization}
\begin{aligned}
\xi_k^*=\argmin_{0\leq \xi\leq1}\;&
\frac{1}{L_c}\sum_{\ell=1}^{L_c}\Delta_{k,\ell}^2(\xi)
\\
&+\frac{\lambda_c}{L_c}\sum_{\ell=1}^{L_c}
\bigl[
\widetilde F_k(a_{k,\ell};\xi)-F_k^{\rm phy}(a_{k,\ell})
\bigr]^2.
\end{aligned}
\end{equation}
where $\eta>0$ is a numerical floor, $\lambda_c\geq0$ controls the absolute-CDF
penalty, and
\begin{equation}\label{normalized_copula_cdf}
\widetilde F_k(a;\xi)
=\Phi_{\mathbf R_{c,k}(\xi)}
\!\left(\Phi^{-1}[1-e^{-a}]\mathbf1_{N_k}\right).
\end{equation}
Hereafter, $\mathbf R_{c,k}=\mathbf R_{c,k}(\xi_k^*)$. This calibration is
performed on additional threshold points; the SNR points used in the reported
figures are reserved for validation. The resulting model remains an
approximation and is not claimed to be identical to the physical joint
correlated-Rayleigh distribution. Hereafter, $\Phi(\cdot)$ and
$\Phi_{\mathbf R_{c,k}}(\cdot)$ denote the univariate standard-normal CDF and
the zero-mean multivariate-normal CDF, respectively.
In particular, $\mathbf R_{c,k}$ is a fitted latent Gaussian correlation
matrix, not the physical power-correlation matrix, whose $(n,m)$ entry is
$|[\mathbf C_k]_{n,m}|^2$.

\begin{proposition}\label{prop:copula_cdf}
Under the calibrated Gaussian-copula approximation, the CDF of the selected
gain is
\begin{equation}\label{copula_cdf}
\widetilde F_{h_k}(x)
=
\Phi_{\mathbf R_{c,k}}
\!\left(
z_k(x)\mathbf1_{N_k}
\right),
\end{equation}
where
\begin{equation}\label{copula_threshold}
z_k(x)
=
\Phi^{-1}\!\left[
1-\exp\!\left(-\frac{x}{\beta_k}\right)
\right],
\end{equation}
and $\Phi^{-1}(\cdot)$ denotes the inverse standard-normal CDF.
\end{proposition}

\begin{proof}
Let $U_{k,n}=F_{X_{k,n}}(X_{k,n})$ and
$Z_{k,n}=\Phi^{-1}(U_{k,n})$. The calibrated Gaussian-copula approximation assumes
$\mathbf Z_k\sim\mathcal N(\mathbf0,\mathbf R_{c,k})$. Hence,
\begin{align}
\widetilde F_{h_k}(x)
&=\Pr(X_{k,1}\leq x,\ldots,X_{k,N_k}\leq x)\nonumber\\
&=\Pr\!\left(
Z_{k,n}\leq
\Phi^{-1}[F_{X_{k,n}}(x)],\ \forall n
\right).
\end{align}
Substituting the common exponential marginal in
\eqref{eq:marginal_gain_cdf} gives \eqref{copula_cdf}.
\end{proof}

\begin{corollary}
\label{cor:uncorrelated_FAS}
If the antenna ports of the FAS of the $k$-th user are spatially uncorrelated, the
channel gain associated with the activated antenna port of the $k$-th
user has the following CDF
\begin{equation}
\label{fh}
F_{h_k}(x)
=
\sum_{n=0}^{N_k}
\binom{N_k}{n}
(-1)^n
\exp\!\left(-\frac{n x}{\beta_k}\right).
\end{equation}
\end{corollary}

\begin{proof}
Under the jointly complex Gaussian model, uncorrelated port coefficients
are independent. Thus the joint probability in \eqref{hkn} factors into
$[F_{X_{k,n_k}}(x)]^{N_k}$. Substituting \eqref{eq:marginal_gain_cdf} and
applying the binomial theorem gives, recalling that
for any integer $N \ge 0$, $(a + b)^N = \sum_{n=0}^{N} \binom{N}{n} a^{N-n} b^n$. This
completes the proof.
\end{proof}

\subsection{OP Analysis}
The OP of the $k$-th NOMA user is the probability that at least one
required layer cannot be decoded, i.e.,
\begin{equation}
P_{\mathrm{out},k}
=
\Pr\!\left(
\bigcup_{j=1}^{k}
\left\{\mathrm{SINR}_{k\rightarrow j}<\tau_j\right\}
\right),
\end{equation}
where $\tau_j = 2^{R_j^{\mathrm{th}}}-1$.
For each decoding stage $j\leq k$, define
\begin{equation}\label{ideal_thresholds}
D_j^{(0)}=p_j-\tau_j\sum_{i=j+1}^{K}p_i,
\qquad
T_k^{(0)}=\max_{1\leq j\leq k}\frac{\tau_j}{D_j^{(0)}}.
\end{equation}

\begin{theorem}
\label{thm:OP_general}
The OP of the $k$-th user in the FAS-assisted NOMA system is given by
\begin{equation}\label{OP_general}
P_{\mathrm{out},k}
=
F_{h_k}\!\left(
\frac{T_k^{(0)}}{\gamma}
\right),
\end{equation}
provided that $D_j^{(0)}>0$ for every $j\leq k$; otherwise,
$P_{\mathrm{out},k}=1$. Note that the CDF expressions of $F_{h_k}(x)$ in \eqref{corr_CDF} and \eqref{fh} are used when
the antenna ports of the FAS of the $k$-th user are spatially correlated and
uncorrelated, respectively.

\end{theorem}

\begin{proof}
Substituting \eqref{eq:ideal_sinr} into the decoding condition
$\mathrm{SINR}_{k\rightarrow j}\geq\tau_j$ gives
$\gamma h_k D_j^{(0)}\geq\tau_j$. If all required stages are feasible,
joint success is equivalent to $h_k\geq T_k^{(0)}/\gamma$.
Taking the probability of the complementary event gives
\eqref{OP_general}. If any required stage is infeasible, outage
occurs with probability one.
\end{proof}

\begin{corollary}\label{cor:copula_op}
Under the calibrated Gaussian-copula approximation, the OP of user $k$ is
\begin{equation}\label{copula_op}
\widetilde P_{\mathrm{out},k}
=
\Phi_{\mathbf R_{c,k}}
\!\left[
z_k\!\left(\frac{T_k^{(0)}}{\gamma}\right)
\mathbf1_{N_k}
\right],
\end{equation}
provided that $D_j^{(0)}>0$ for every $j\leq k$; otherwise,
$\widetilde P_{\mathrm{out},k}=1$.
\end{corollary}

\begin{proof}
Substituting the copula CDF \eqref{copula_cdf} into the outage expression
\eqref{OP_general} directly gives \eqref{copula_op}.
\end{proof}

%\begin{corollary}
%\label{cor:OP_uncorrelated}
%For uncorrelated FAS, i.e., $\mathbf{R}_k=\mathbf{I}_{N_k}$, the OP of the $k$-th user reduces to
%\begin{align}
%P_{\mathrm{out},k}
%&=\sum_{n=0}^{N_k}
%\binom{N_k}{n}
%(-1)^n
%\exp\!\left(
%-\frac{n\,\tau_k}{
%\beta_k \gamma\!\left(p_k-\tau_k\sum\limits_{i=k+1}^{K} p_i\right)}
%\right),
%\end{align}
%provided that $p_k > \tau_k \sum_{i=k+1}^{K} p_i$.
%\end{corollary}

%\begin{proof}
%According to Theorem~\ref{thm:OP_general}, the OP of the $k$-th
%user is expressed in terms of the CDF of the channel gain associated with the
%activated antenna port of the $k$-th user. For the uncorrelated FAS case, the CDF
%of the channel gain is given in Corollary~\ref{cor:uncorrelated_FAS}. Substituting
%\(
%x =
%\frac{\tau_k}{
%\gamma\!\left(p_k-\tau_k\sum\limits_{i=k+1}^{K} p_i\right)}
%\)
%into this CDF directly yields the desired expression for
%$P_{\mathrm{out},k}$, which completes the proof.
%\end{proof}

\subsection{High-SNR OP Analysis}

\begin{theorem}
\label{thm:highSNR_OP}
For the physical correlated-Rayleigh model in \eqref{physical_channel_model}, the OP of the $k$-th user at high
SNR is asymptotically given by
\begin{equation}\label{highOP}
P_{\mathrm{out},k}
\sim
\frac{1}{\det(\mathbf C_k)}
\left(
\frac{T_k^{(0)}}{\beta_k\gamma}
\right)^{N_k},
\qquad \gamma\rightarrow\infty,
\end{equation}
provided that $D_j^{(0)}>0$ for every $j\leq k$.
\end{theorem}

\begin{proof}
Let $x_k=T_k^{(0)}/\gamma$. From Theorem~\ref{thm:OP_general},
$P_{\mathrm{out},k}=F_{h_k}(x_k)$, and $x_k\to0$ as $\gamma\to\infty$.
In \eqref{corr_CDF}, apply the change of variables
$\mathbf z=\sqrt{x_k/\beta_k}\,\mathbf u$. The real $2N_k$-dimensional
Jacobian is $(x_k/\beta_k)^{N_k}$ and the new integration region is
$\{\mathbf u:|u_n|\leq1,\ n=1,\ldots,N_k\}$. Hence,
\begin{equation}
\begin{aligned}
F_{h_k}(x_k)
&=\frac{(x_k/\beta_k)^{N_k}}{\pi^{N_k}\det(\mathbf C_k)}
\\
&\quad\times\int_{|u_n|\leq1}
\exp\!\left(-\frac{x_k}{\beta_k}\mathbf u^{\mathsf H}\mathbf C_k^{-1}\mathbf u\right)
\mathrm d^{2N_k}\mathbf u.
\end{aligned}
\end{equation}
The exponential converges uniformly to one over this bounded region, whose
volume is $\pi^{N_k}$. Therefore,
$F_{h_k}(x_k)\sim(x_k/\beta_k)^{N_k}/\det(\mathbf C_k)$, and substituting
$x_k=T_k^{(0)}/\gamma$ yields \eqref{highOP}.
\end{proof}

\begin{corollary}
\label{cor:diversity_coding_OP}
For the nonsingular correlated-Rayleigh model in \eqref{physical_channel_model},
the high-SNR OP of the $k$-th user in \eqref{highOP} can be written as
\begin{equation}
P_{\mathrm{out},k}
\sim
G_k \, \gamma^{-d_k},
\qquad \gamma\rightarrow\infty,
\end{equation}
where the achievable diversity order and asymptotic outage coefficient are given, respectively, by
\begin{equation}\label{diversity}
d_k = N_k,
\end{equation}
and
\begin{equation}\label{code}
G_k
=
\frac{1}{\det(\mathbf C_k)}
\left(
\frac{T_k^{(0)}}{\beta_k}
\right)^{N_k},
\end{equation}
provided that $D_j^{(0)}>0$ for every $j\leq k$.
\end{corollary}

\begin{proof}
The exponent of $\gamma$ and its coefficient in \eqref{highOP}
give \eqref{diversity} and \eqref{code}, respectively.
\end{proof}

\begin{remark}
Corollary~\ref{cor:diversity_coding_OP} reveals that a nonsingular spatial
covariance matrix preserves the full diversity order $N_k$, while correlation
changes the asymptotic coefficient through $1/\det(\mathbf C_k)$. The
uncorrelated result is recovered by setting $\mathbf C_k=\mathbf I_{N_k}$.
Moreover, $G_k$ is jointly determined by the spatial covariance matrix, the
average channel-power gain $\beta_k$, the target thresholds
$\{\tau_j\}_{j=1}^{k}$, and the complete NOMA power-allocation vector
$\{p_i\}_{i=1}^{K}$ through $T_k^{(0)}$.
\end{remark}

\begin{remark}
The physical high-SNR result in \eqref{highOP} must not be assigned to the
calibrated Gaussian copula. For any fixed nonidentity
$\mathbf R_{c,k}$, the Gaussian-copula lower tail generally has a different
power-law exponent and a logarithmic correction. Consequently, calibration
provides a finite-operating-range approximation; it cannot make the two joint
distributions identical for all thresholds or preserve the physical tail law
as $\gamma\rightarrow\infty$.
\end{remark}

\section{Practical Impairments}
\label{sec:impairments}

The ideal analysis assumes that each user selects its strongest instantaneous
port and cancels every previously decoded NOMA signal perfectly. We now
distinguish errors in the port decision from errors during data detection.
For consistency with the correlated Rayleigh channel model in
Section~\ref{sec:system_model}, let
$\mathbf g_k=(g_{k,1},\ldots,g_{k,N_k})^{\mathsf T}
\sim\mathcal{CN}(\mathbf 0,\mathbf C_k)$, where $\mathbf C_k$ is the
complex-channel covariance obtained from \eqref{correlation}. The user
indices specify a fixed SIC decoding order: user $k$ must successfully
decode signals $1,\ldots,k$.
The calibrated gain-domain Gaussian copula in
Proposition~\ref{prop:copula_cdf} is not
used in this section because it does not specify the joint complex phases
required by additive channel-estimation and channel-aging models.

\subsection{Port-Selection and Data-Phase CEE}
\label{subsec:cee}

Let $\widehat{\mathbf g}_k$ denote the estimated channel vector available for
port selection. Following the estimate-plus-error model in
\cite{Aldababsa2022Unified}, the current channel in the absence of feedback
delay is written as
\begin{equation}
\label{eq:cee_observation}
\mathbf g_k=\widehat{\mathbf g}_k+\mathbf e_{k,\mathrm{cee}},
\end{equation}
where $\widehat{\mathbf g}_k\sim
\mathcal{CN}(\mathbf0,\widehat{\mathbf C}_k)$ and
$\mathbf e_{k,\mathrm{cee}}\sim
\mathcal{CN}(\mathbf0,\boldsymbol\Sigma_{k,\mathrm{cee}})$ are independent,
with
\begin{equation}
\label{eq:cee_covariances}
\widehat{\mathbf C}_k=(1-\nu_k)\mathbf C_k,
\qquad
\boldsymbol\Sigma_{k,\mathrm{cee}}=\nu_k\mathbf C_k,
\qquad 0\leq\nu_k<1.
\end{equation}
Thus $\mathbb E[\mathbf g_k\mathbf g_k^{\mathsf H}]=\mathbf C_k$,
and the estimation-error model preserves the spatial covariance of the FAS
ports. The selected index and
its \emph{true} channel gain are
\begin{equation}
\label{eq:imperfect_selection}
n_k^\star=\arg\max_n|\widehat g_{k,n}|^2,\qquad
h_k^{\mathrm{sel}}=\beta_k|g_{k,n_k^\star}|^2.
\end{equation}
In general, $h_k^{\mathrm{sel}}$ is not equal to the maximum gain
$h_k$ defined in \eqref{h_k_max}.

We separately represent residual data-phase CEE
by an effective interference power $\gamma\epsilon_k$, where
$\epsilon_k\geq0$. This assumes that a refined channel estimate is
available after port activation and that its remaining detection error
can be modeled as uncorrelated Gaussian interference, consistently with the
standard error-as-noise treatment in \cite{Aldababsa2022Unified}. Unlike the
model in that work, which incorporates CEE and delay into data detection, the
present formulation separates a selection-only error from a residual
data-phase error so that their different asymptotic effects can be identified.
The parameters
$\nu_k$ and $\epsilon_k$ therefore describe different operations:
$\nu_k$ affects \emph{which port is chosen}, whereas $\epsilon_k$
affects \emph{decoding at that port}. Setting $\epsilon_k=0$ isolates
selection error; setting $\nu_k=0$ isolates data-phase CEE.

\subsection{FBD}
\label{subsec:fbd}

Let $\widehat{\mathbf g}_k^{(\tau)}$ denote the outdated version of the
estimated channel vector used to select the port. In accordance with the
CEE/FBD decomposition in \cite{Aldababsa2022Unified}, the current
channel is modeled as
\begin{equation}
\label{eq:aged_observation}
\mathbf g_k=
\rho_k\widehat{\mathbf g}_k^{(\tau)}
+\mathbf e_{k,\mathrm{cee}}
+\mathbf e_{k,\mathrm{fbd}},
\end{equation}
where $\widehat{\mathbf g}_k^{(\tau)}\sim
\mathcal{CN}(\mathbf0,\widehat{\mathbf C}_k)$ and the mutually independent
FBD error satisfies
\begin{equation}
\label{eq:fbd_error_covariance}
\mathbf e_{k,\mathrm{fbd}}
\sim\mathcal{CN}
\left(\mathbf0,
(1-|\rho_k|^2)\widehat{\mathbf C}_k\right).
\end{equation}
The temporal correlation is
\begin{equation}
\label{eq:temporal_correlation}
\rho_k=J_0(2\pi f_{D,k}T_{d,k}),\qquad a_k=|\rho_k|^2,
\end{equation}
where $f_{D,k}T_{d,k}$ is the normalized FBD. Defining
\begin{equation}
\label{eq:equivalent_selection_error}
\mathbf e_{k,s}=\mathbf e_{k,\mathrm{cee}}+
\mathbf e_{k,\mathrm{fbd}},\qquad
\boldsymbol\Sigma_{k,s}
=\mathbf C_k-a_k\widehat{\mathbf C}_k,
\end{equation}
gives $\mathbf g_k=\rho_k\widehat{\mathbf g}_k^{(\tau)}+
\mathbf e_{k,s}$ and preserves
$\mathbb E[\mathbf g_k\mathbf g_k^{\mathsf H}]=\mathbf C_k$.
The timely-information case has $a_k=1$;
FBD alone is represented by $a_k<1$ and
$\nu_k=\epsilon_k=0$. Equation \eqref{eq:aged_observation} models
aging of the port-decision information. Errors in a transmitted
port-index bit sequence would require an additional feedback-channel
model.

\subsection{Residual SIC}
\label{subsec:sic_error}

Let $\delta_k\geq0$ denote the fraction of power remaining from signals
previously decoded and nominally canceled by user $k$, following the
fractional residual-interference model in \cite{9267797}. The
CEE/FBD framework in \cite{Aldababsa2022Unified} does not itself
model imperfect SIC; hence, these two impairment mechanisms are kept
separate. At decoding
stage $j\leq k$, define
\[
A_j=\sum_{i=j+1}^{K}p_i,\qquad
B_j=\sum_{i=1}^{j-1}p_i.
\]
Treating the cancellation residue as uncorrelated effective
interference, the operational SINR is
\begin{equation}
\label{eq:impaired_sinr}
\mathrm{SINR}_{k\rightarrow j}^{\mathrm{imp}}
=
\frac{p_j\gamma h_k^{\mathrm{sel}}}
{\gamma h_k^{\mathrm{sel}}(A_j+\delta_k B_j)
 +1+\gamma\epsilon_k}.
\end{equation}
There is no SIC residue at the first decoding stage because $B_1=0$.
A failure to decode any earlier stage is counted as outage; subsequent
stages are not treated as if that cancellation had succeeded.

For $\tau_j=2^{R_j^{\mathrm{th}}}-1$, define
\begin{equation}
\label{eq:impaired_feasibility}
D_j(\delta_k)
=p_j-\tau_j(A_j+\delta_k B_j).
\end{equation}
If $D_j(\delta_k)\leq0$ for any required stage $j\leq k$, that stage
cannot meet its target rate, irrespective of transmit SNR. Otherwise,
all required stages succeed precisely when
\begin{equation}
\label{eq:impaired_threshold}
h_k^{\mathrm{sel}}
\geq
T_k(\delta_k)\bigl(\gamma^{-1}+\epsilon_k\bigr),
\qquad
T_k(\delta_k)
=\max_{1\leq j\leq k}
\frac{\tau_j}{D_j(\delta_k)}.
\end{equation}
The maximum is necessary because user $k$ must decode every preceding
NOMA layer, not only its own signal.

\subsection{Combined CEE, FBD, and SIC Error}
\label{subsec:combined_impairments}

The combined model uses $a_k<1$ and $\nu_k>0$ in
\eqref{eq:aged_observation}, $\epsilon_k\geq0$ for data-phase
estimation error, and $\delta_k\geq0$ in
\eqref{eq:impaired_sinr}. For compactness, define
$\mathbf q_k\triangleq\widehat{\mathbf g}_k^{(\tau)}$, so that
$\mathbf q_k\sim\mathcal{CN}(\mathbf0,\widehat{\mathbf C}_k)$.
By \eqref{eq:aged_observation}--\eqref{eq:equivalent_selection_error},
\begin{equation}
\label{eq:conditional_channel}
\mathbf g_k\mid\mathbf q_k
\sim\mathcal{CN}(\mathbf M_k\mathbf q_k,\mathbf S_k),
\end{equation}
where
\begin{equation}
\label{eq:conditional_matrices}
\mathbf M_k=\rho_k\mathbf I_{N_k},
\qquad
\mathbf S_k=\boldsymbol\Sigma_{k,s}.
\end{equation}
For $n_k^\star=\arg\max_n|q_{k,n}|^2$, write
$\mu_k=[\mathbf M_k\mathbf q_k]_{n_k^\star}$ and
$v_k=[\mathbf S_k]_{n_k^\star n_k^\star}$. Since
$\widehat{\mathbf C}_k=(1-\nu_k)\mathbf C_k$ and
$[\mathbf C_k]_{n,n}=1$, this conditional variance simplifies to
$v_k=1-a_k(1-\nu_k)$.
When $v_k>0$, the
conditional variable $2|g_{k,n_k^\star}|^2/v_k$ has a noncentral
chi-squared distribution with two degrees of freedom and noncentrality
$2|\mu_k|^2/v_k$. Consequently, the CDF of the \emph{true selected
gain} is
\begin{equation}
\label{eq:true_selected_cdf}
F_{h_k^{\mathrm{sel}}}(x)
=
\mathbb E_{\mathbf q_k}\!\left[
F_{\chi_2^{\prime\,2}(2|\mu_k|^2/v_k)}
\!\left(\frac{2x}{\beta_k v_k}\right)
\right],
\qquad x\geq0,
\end{equation}
with $\mathbf q_k\sim
\mathcal{CN}(\mathbf0,\widehat{\mathbf C}_k)$.

\begin{theorem}
\label{thm:combined_op}
For positive target rates, the OP of user $k$ under
the combined impairments is
\begin{equation}
\label{eq:combined_op}
P_{\mathrm{out},k}^{\mathrm{imp}}
=
F_{h_k^{\mathrm{sel}}}
\!\left(
T_k(\delta_k)(\gamma^{-1}+\epsilon_k)
\right),
\end{equation}
provided $D_j(\delta_k)>0$ for every $j\leq k$. Otherwise,
$P_{\mathrm{out},k}^{\mathrm{imp}}=1$.
\end{theorem}

\begin{proof}
Multiplying the positive denominator of
\eqref{eq:impaired_sinr} gives
$\gamma h_k^{\mathrm{sel}}D_j(\delta_k)
\geq\tau_j(1+\gamma\epsilon_k)$ as the success condition
for stage $j$. Requiring this condition for all $j\leq k$ gives
\eqref{eq:impaired_threshold}. Its complementary event has probability
\eqref{eq:combined_op}, using the CDF in
\eqref{eq:true_selected_cdf}.
\end{proof}

For $a_k=1$ and $\nu_k=0$, we have
$\widehat{\mathbf C}_k=\mathbf C_k$ and the conditional covariance in
\eqref{eq:conditional_matrices} is zero; the deterministic conditional
limit of \eqref{eq:true_selected_cdf} recovers ideal instantaneous
port selection. Setting the other impairment parameters to zero
recovers the separate CEE, FBD, and residual SIC cases.

\subsection{High-SNR Analysis Under Practical Impairments}
\label{subsec:impairment_asymptotics}

Assume first that every required $D_j(\delta_k)>0$ and that
$\epsilon_k=0$. A fixed selection error $\nu_k>0$, or fixed
feedback aging $a_k<1$, gives $v_k>0$. The conditional complex-Gaussian
density at zero then yields
\begin{equation}
\label{eq:selected_small_gain}
\begin{aligned}
F_{h_k^{\mathrm{sel}}}(x)&=c_kx+o(x),\\
c_k&=\frac{1}{\beta_k}
\mathbb E_{\mathbf q_k}\!\left[
\frac{\exp(-|\mu_k|^2/v_k)}{v_k}
\right]>0.
\end{aligned}
\end{equation}
Substituting into \eqref{eq:combined_op} gives
\begin{equation}
\label{eq:selection_error_asymptotic}
P_{\mathrm{out},k}^{\mathrm{imp}}
\sim c_kT_k(\delta_k)\gamma^{-1}.
\end{equation}
Thus fixed uncertainty in port selection reduces the diversity
order to one, even when $N_k>1$. This result applies separately
to selection CEE, FBD, and their combination when
$\epsilon_k=0$.

For residual SIC \emph{alone}, port selection remains ideal.
If $\mathbf C_k$ is nonsingular, its complex-Gaussian density at
zero gives
\begin{equation}
\label{eq:sic_only_asymptotic}
P_{\mathrm{out},k}^{\mathrm{SIC}}
\sim
\frac{[T_k(\delta_k)/\beta_k]^{N_k}}
{\det(\mathbf C_k)}
\gamma^{-N_k}.
\end{equation}
Feasible residual SIC therefore changes the leading outage
coefficient without necessarily reducing diversity. If any
$D_j(\delta_k)\leq0$, the outage is instead identically one.

Finally, a fixed data-phase estimation-interference variance
$\epsilon_k>0$ produces
\begin{equation}
\label{eq:cee_outage_floor}
\lim_{\gamma\rightarrow\infty}
P_{\mathrm{out},k}^{\mathrm{imp}}
=
F_{h_k^{\mathrm{sel}}}
\!\left(T_k(\delta_k)\epsilon_k\right)>0,
\end{equation}
provided the SIC stages remain feasible. The diversity order
is then zero. This floor follows from the specified data-phase
error term. If CEE or feedback aging also persists during data detection, as
in \cite{Aldababsa2022Unified}, its equivalent error variance is included in
$\epsilon_k$ and a floor consequently results. In contrast, selection-only
CEE, selection-only delay, and feasible residual SIC do not independently
imply an SNR-independent floor.

\section{Numerical Results}
\label{sec:numerical}

We evaluate the OP of a three-user downlink FAS--NOMA system over transmit
SNRs from $0$ to $30$~dB. The power-allocation coefficients and large-scale
channel gains are $\mathbf{p}=[0.55,0.30,0.15]$ and
$\boldsymbol{\beta}=[0.25,0.50,1.00]$, respectively. All users have the
same target rate, $R_k^{\mathrm{th}}=0.5$~bit/s/Hz for $k=1,2,3$.
The correlated Rayleigh channel model uses the spatial covariance in
\eqref{correlation}. A user is in outage if any decoding stage required
by the fixed SIC order fails. We compute the OP for correlated ports
using the physical selected-gain CDF and compare it with the Monte Carlo
estimates shown by the simulation markers.

\begin{figure*}[t]
\centering
\includegraphics[width=0.95\textwidth]{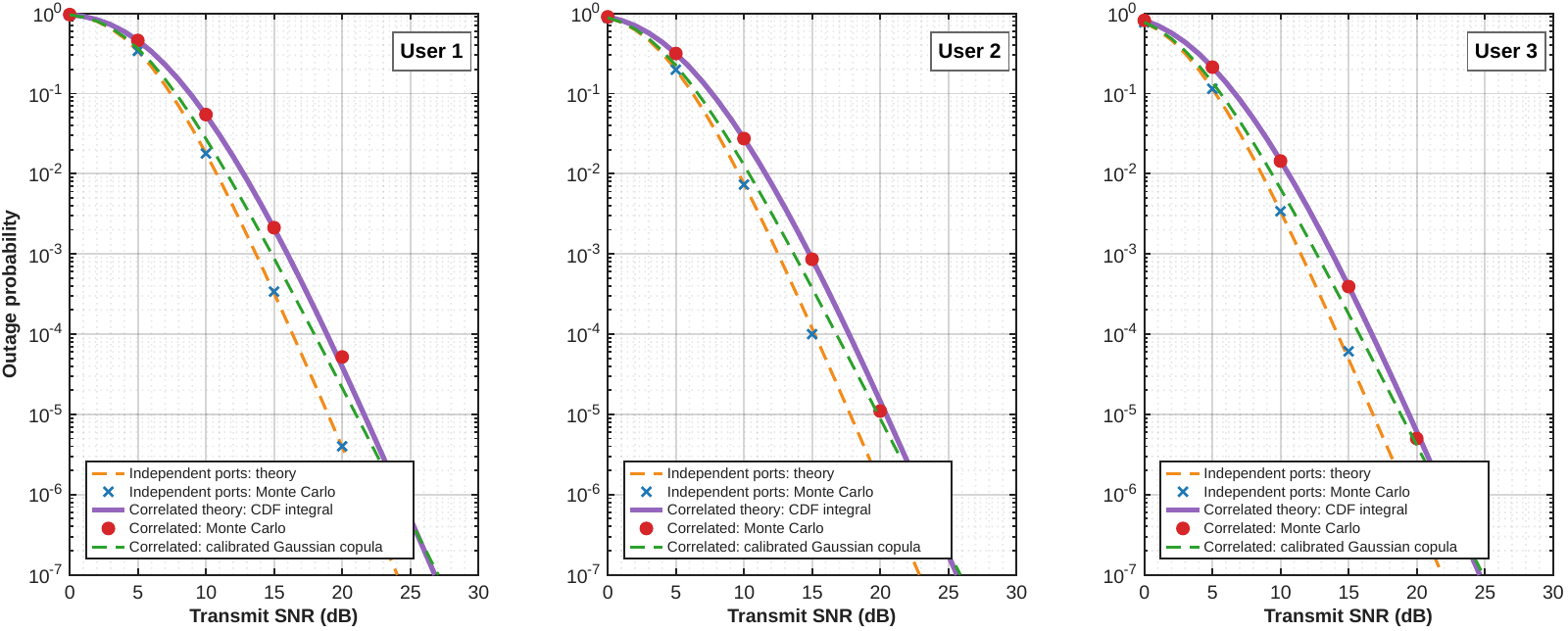}
\caption{Outage probability of the three users under ideal operation with independent and spatially correlated ports ($K=3$, $2\times2$ port grid, $W_x=W_y=0.2\lambda$, $\mathbf{p}=[0.55,0.30,0.15]$, $\boldsymbol{\beta}=[0.25,0.50,1.00]$, and $R_k^{\mathrm{th}}=0.5$).}
\label{fig:num_corr}
\end{figure*}

Fig.~\ref{fig:num_corr} compares the OPs for independent and spatially correlated FAS ports under ideal operation. For all three users, independent ports yield lower outage over the plotted SNR range. Spatial correlation makes the port gains fade together more often, increasing the probability that even the strongest port falls below the gain required for successful decoding. The CDF-integral curves agree closely with the Monte Carlo markers for correlated ports, while the calibrated Gaussian copula reproduces the overall trend with visible deviations at low outage probabilities. For the operating point shown, User~1 has the highest outage and User~3 has the lowest. This ordering is governed by the decoding threshold normalized by the large-scale channel gain. The threshold accounts for the most demanding of all SIC stages required by each user. With the same port geometry, User~3's stronger large-scale channel more than offsets the need to decode additional signals, giving it the lowest normalized threshold. User~1's weaker large-scale channel gives it the highest normalized threshold, even though it decodes only its own signal.

\begin{figure*}[t]
\centering
\includegraphics[width=0.95\textwidth]{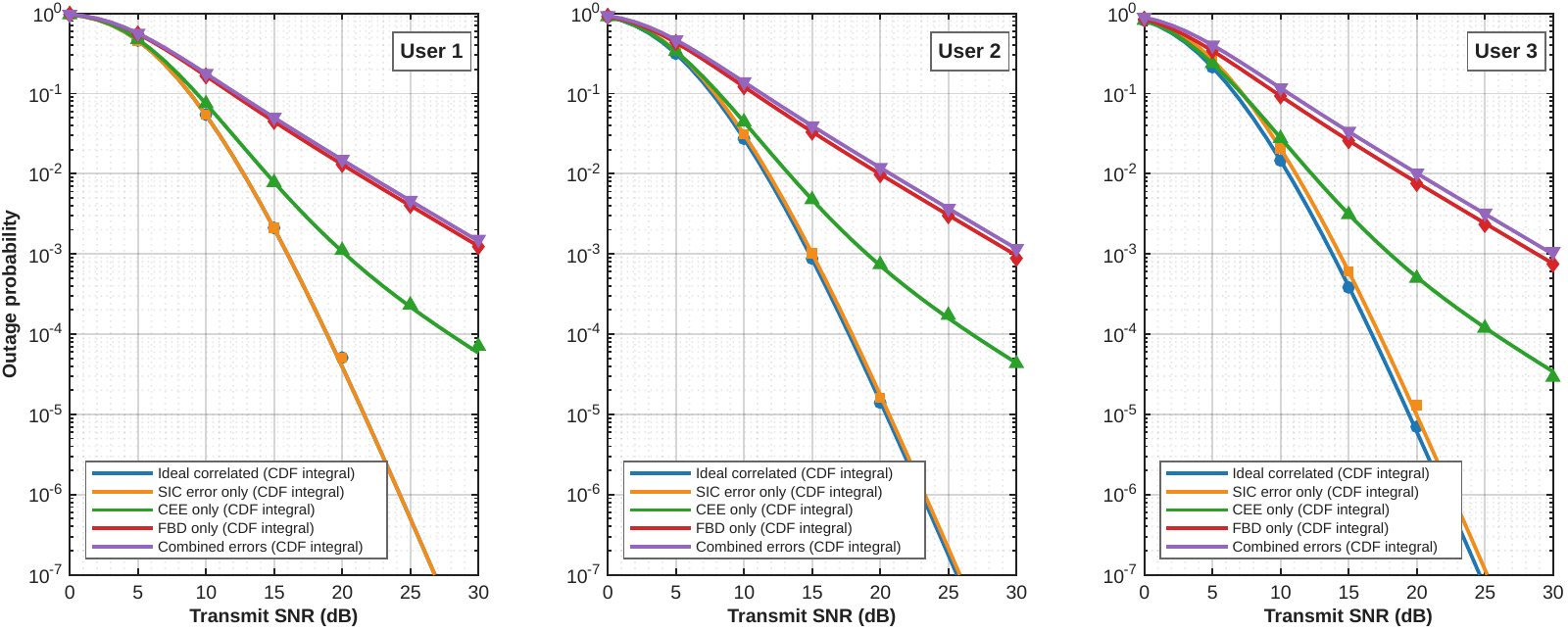}
\caption{CDF-integral outage predictions for the three users under ideal operation and isolated or combined impairments ($K=3$, $2\times2$ port grid, $W_x=W_y=0.2\lambda$, $\mathbf{p}=[0.55,0.30,0.15]$, $\boldsymbol{\beta}=[0.25,0.50,1.00]$, $R_k^{\mathrm{th}}=0.5$, $\nu_k=0.05$, $a_k=0.70$, $\delta_k=0.05$, and $\epsilon_k=0.005$). The markers denote Monte Carlo simulation results.}
\label{fig:num_impairments}
\end{figure*}

Fig.~\ref{fig:num_impairments} compares the CDF-integral outage predictions for ideal correlated operation, residual SIC alone, port-selection CEE alone, FBD alone, and combined errors. At high SNR, FBD and combined errors yield the highest OPs for all three users. Both FBD and port-selection CEE can cause the receiver to select a port whose actual gain is below the strongest available gain. In the adopted model, the squared correlation between the channel observation used for selection and the current channel is $a_k(1-\nu_k)$. For the settings shown, FBD reduces this correlation more than CEE alone, which explains its larger outage penalty. Their joint presence further reduces the correlation and increases the likelihood of selecting a weak port. In contrast, residual SIC leaves port selection intact and raises the gain required for decoding at stages where cancellation has taken place. As long as these stages remain feasible, residual SIC preserves the ideal diversity order, whereas either selection impairment reduces it to one. This difference explains why the residual-SIC curves remain closer to the ideal reference at high SNR. User~1 is unaffected by residual SIC because it performs no cancellation. The relative penalties depend on the impairment levels used in the comparison.

For clarity, the following figures present numerical results for User~2 as a representative case. The users generally exhibit similar qualitative outage trends, although the magnitude of the degradation depends on the user and the impairment.

\begin{figure}[t]
\centering
\includegraphics[width=\columnwidth]{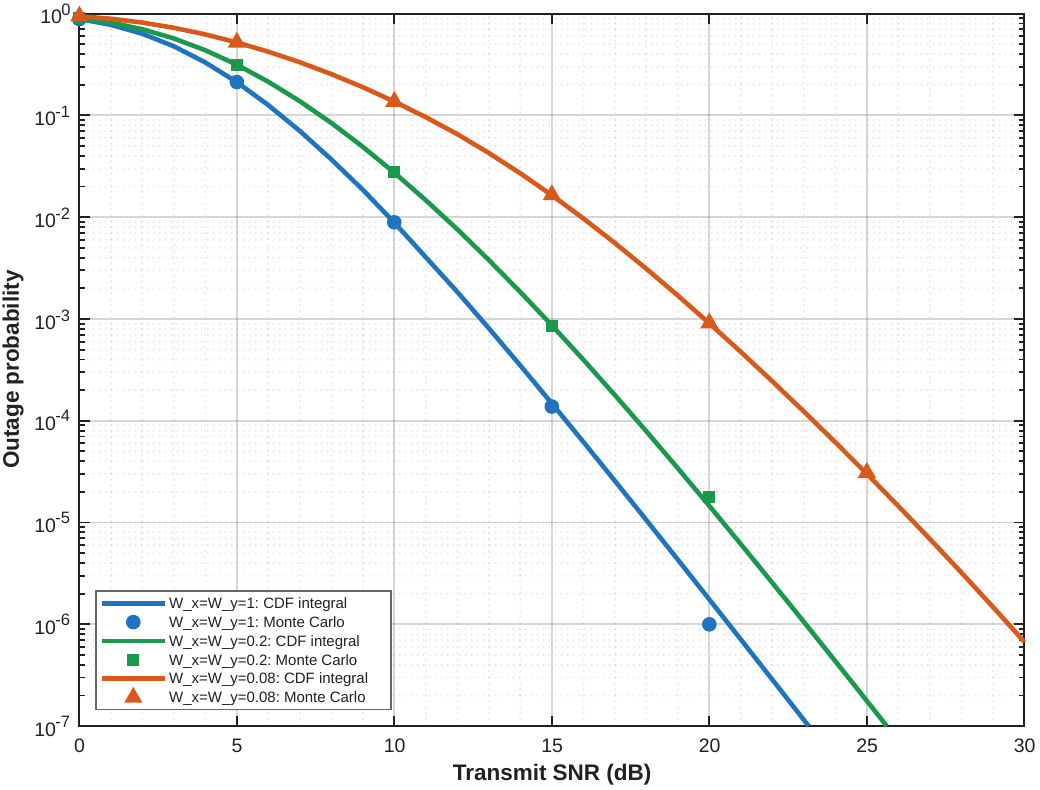}
\caption{Effect of the normalized square port-region size on User~2 outage ($K=3$, $2\times2$ port grid,  $R_k^{\mathrm{th}}=0.5$, and $W_2^{(x)}=W_2^{(y)}\in\{0.08,0.2,1\}$).}
\label{fig:num_aperture}
\end{figure}

Fig.~\ref{fig:num_aperture} shows the effect of the square port-region size on the OP of User~2. At $15$~dB, increasing $W_2^{(x)}=W_2^{(y)}$ from $0.08$ to $0.2$ and then to $1$ reduces the OP from approximately $1.7\times10^{-2}$ to $9\times10^{-4}$ and $1.4\times10^{-4}$, respectively. With a fixed number of ports, a larger region increases the spacing between adjacent ports. For the geometries considered, this increased spacing weakens the spatial correlation between the port gains, making it less likely that all ports simultaneously fall below the gain required for successful decoding. The receiver is therefore more likely to find a port that meets the decoding threshold.

\begin{figure}[t]
\centering
\includegraphics[width=\columnwidth]{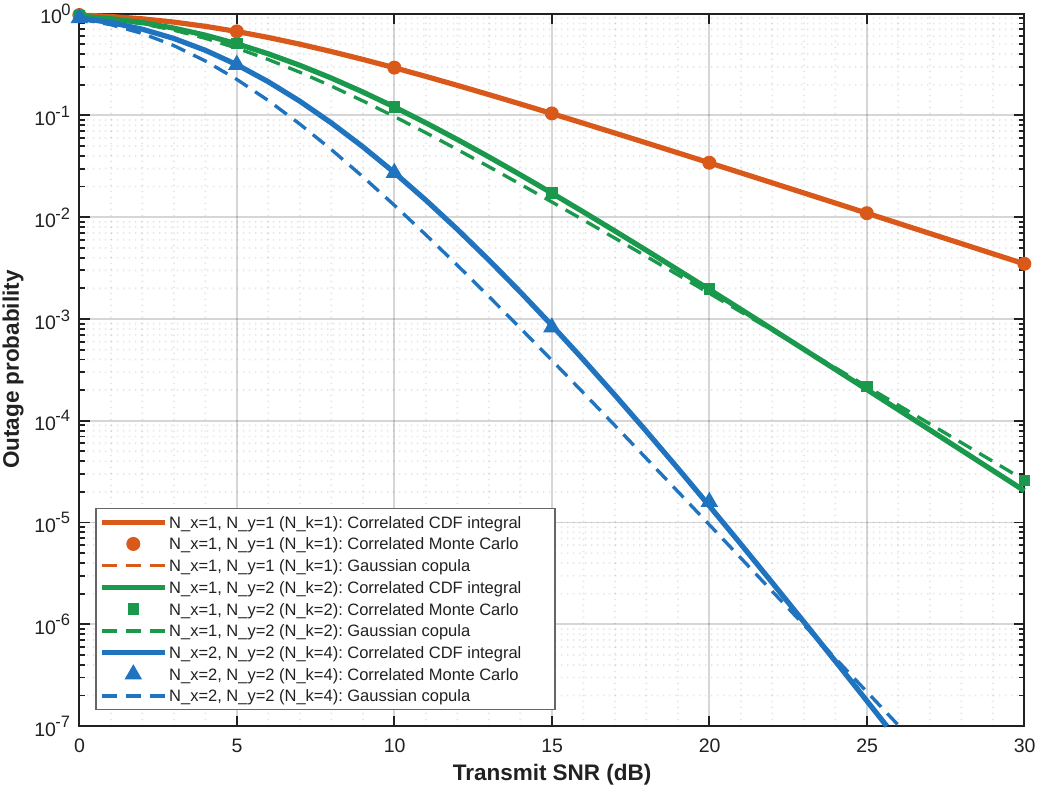}
\caption{Effect of the number of FAS ports on User~2 outage ($K=3$, $W_x=W_y=0.2\lambda$, and $1\times 1$, $1\times 2$, and $2\times 2$ port grids).}
\label{fig:num_ports}
\end{figure}

Fig.~\ref{fig:num_ports} compares the OP of User~2 for $1\times1$, $1\times2$, and $2\times2$ port grids. At $20$~dB, the CDF-integral outage decreases from approximately $3.5\times10^{-2}$ with one port to $2\times10^{-3}$ with two ports and $2\times10^{-5}$ with four ports. Under ideal selection, an outage occurs only when all candidate port gains fall below the decoding threshold. Adding ports makes this joint event less likely in the tested grids. At high SNR, the threshold decreases in proportion to $\gamma^{-1}$, and the joint probability that all $N_k$ gains lie below a small threshold scales as its $N_k$th power when the channel covariance is nonsingular. This explains the steeper outage decay for larger grids and agrees with the diversity order in \eqref{diversity}. For the four-port grid, the Gaussian-copula curve lies below the CDF-integral curve over part of the SNR range because the fitted copula underestimates the probability that all four gains simultaneously fall below the corresponding decoding thresholds. The copula preserves the individual Rayleigh power-gain marginals, so the discrepancy comes from its approximation of the joint lower tail.

\begin{figure}[t]
\centering
\includegraphics[width=\columnwidth]{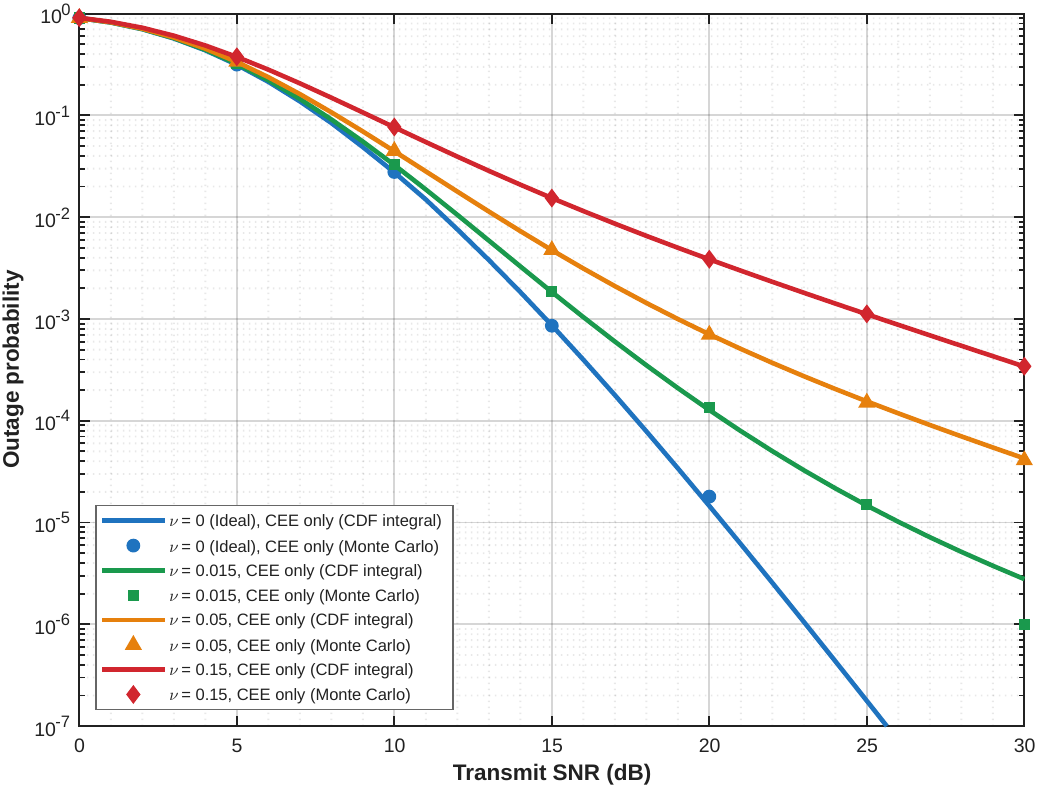}
\caption{Effect of port-selection CEE on User~2 outage ($K=3$, $2\times2$ port grid, $W_x=W_y=0.2\lambda$, and $\nu_2\in\{0,0.015,0.05,0.15\}$).}
\label{fig:num_cee}
\end{figure}

\begin{figure}[t]
\centering
\includegraphics[width=\columnwidth]{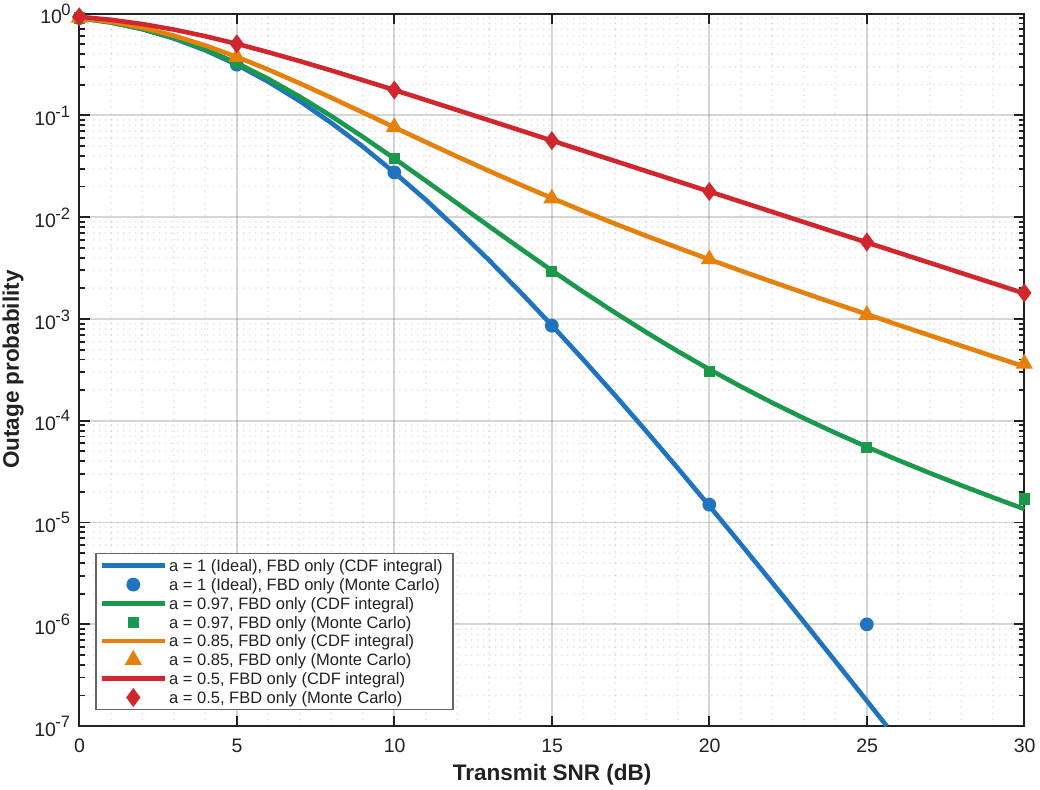}
\caption{Effect of feedback aging on User~2 outage ($K=3$, $2\times2$ port grid, $W_x=W_y=0.2\lambda$, and $a_2\in\{1,0.97,0.85,0.5\}$).}
\label{fig:num_delay}
\end{figure}

Figs.~\ref{fig:num_cee} and~\ref{fig:num_delay} isolate the effects of CEE and FBD on port selection. In Fig.~\ref{fig:num_cee}, increasing the normalized estimation-error variance $\nu_2$ from $0$ to $0.015$, $0.05$, and $0.15$ makes the estimated port gains less reliable for identifying the strongest port. In Fig.~\ref{fig:num_delay}, decreasing the squared temporal correlation $a_2$ from $1$ to $0.97$, $0.85$, and $0.5$ weakens the relationship between the gains used for selection and those available during data transmission. At $30$~dB, the OP is of order $10^{-3}$ for $a_2=0.5$ and of order $10^{-5}$ for $a_2=0.97$. Under ideal selection, outage requires all candidate port gains to fall below the decoding threshold. With either fixed selection impairment, the chosen port can be in a deep fade during data transmission even when another port has sufficient gain. The probability that the actual gain of the chosen port falls below a small threshold is asymptotically proportional to that threshold. Since the threshold decreases as $\gamma^{-1}$, both impairments yield first-order diversity, as given in \eqref{eq:selection_error_asymptotic}.

\begin{figure}[t]
\centering
\includegraphics[width=\columnwidth]{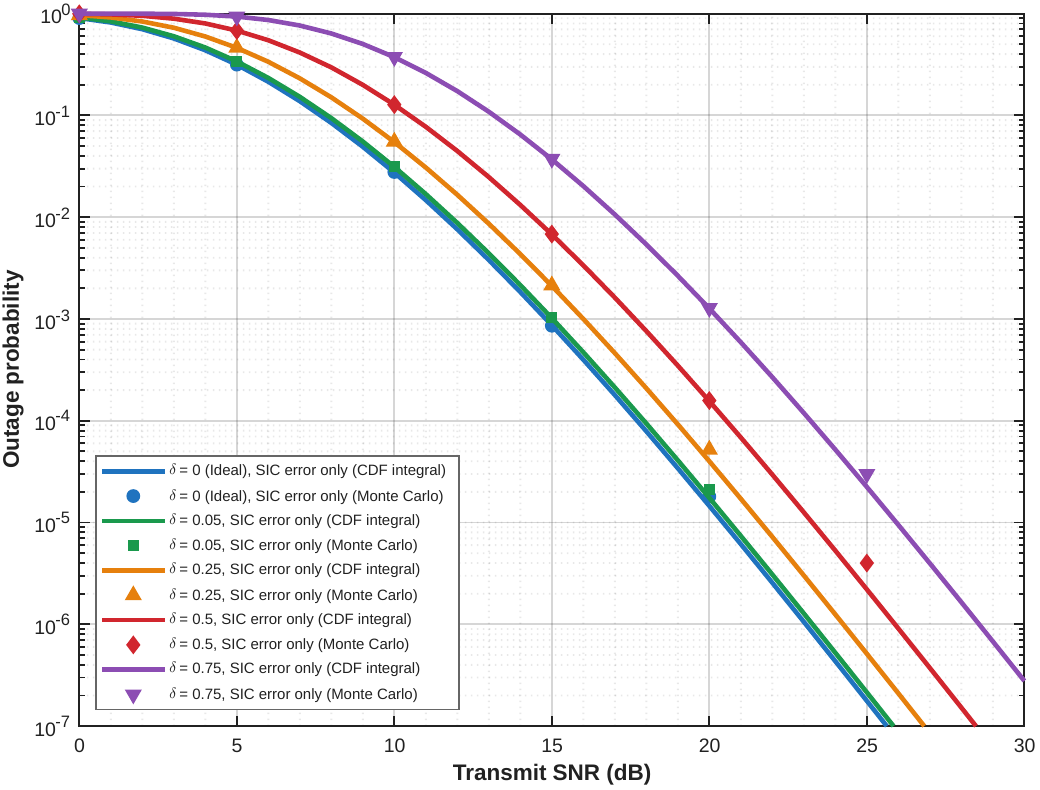}
\caption{Effect of the residual SIC fraction on User~2 outage ($K=3$, $2\times2$ port grid, $W_x=W_y=0.2\lambda$, and $\delta_2\in\{0,0.05,0.25,0.5,0.75\}$).}
\label{fig:num_sic}
\end{figure}

Fig.~\ref{fig:num_sic} shows the effect of increasing the residual SIC fraction $\delta_2$ from $0$ to $0.05$, $0.25$, $0.5$, and $0.75$. A larger $\delta_2$ leaves more interference from User~1's signal when User~2 decodes its own signal. This lowers the SINR at a given channel gain and raises the minimum gain required for successful decoding. For the values shown, both decoding stages remain feasible, so the overall gain threshold still scales as $\gamma^{-1}$, with a larger coefficient as residual interference increases. Port selection continues to use the true channel gains, so outage still requires all four candidate gains to fall below this threshold. The resulting OP increases with $\delta_2$ while retaining the ideal high-SNR diversity order of four, as predicted by \eqref{eq:sic_only_asymptotic}.

\begin{figure}[t]
\centering
\includegraphics[width=\columnwidth]{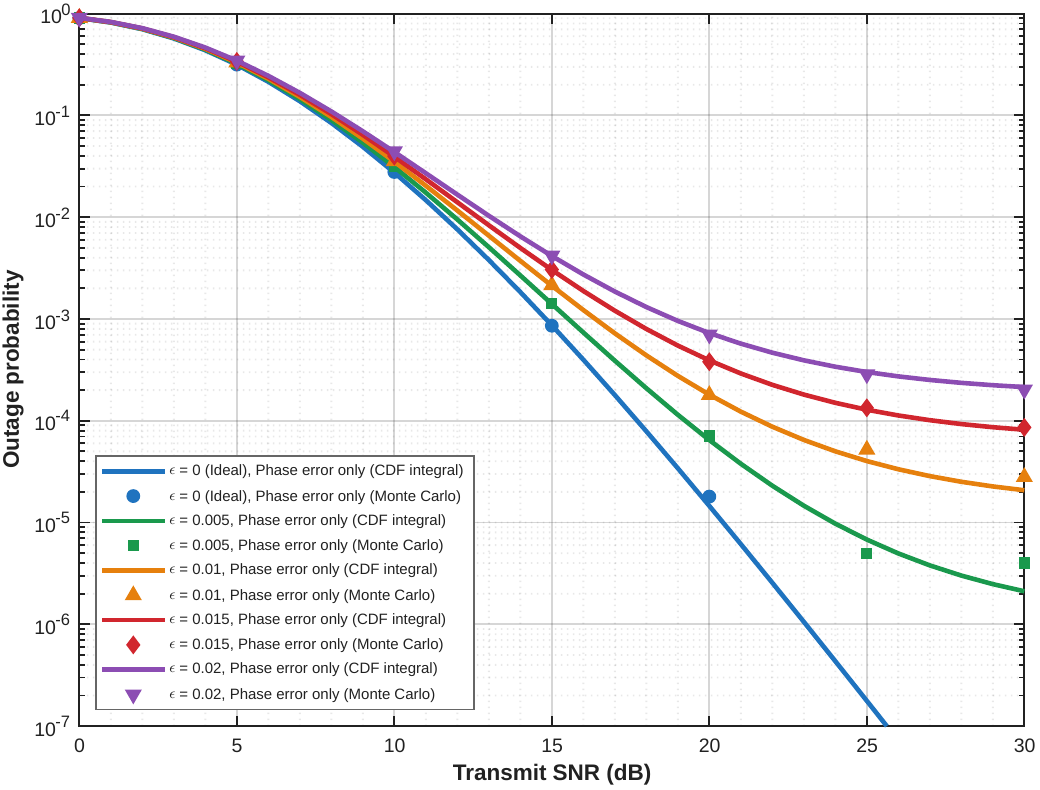}
\caption{Effect of the effective data-phase error power on User~2 outage ($K=3$, $2\times2$ port grid, $W_x=W_y=0.2\lambda$, and $\epsilon_2\in\{0,0.005,0.01,0.015,0.02\}$).}
\label{fig:num_data}
\end{figure}

Fig.~\ref{fig:num_data} shows the effect of increasing the effective data-phase error power $\epsilon_2$ from $0$ to $0.005$, $0.01$, $0.015$, and $0.02$. At low SNR, receiver noise dominates the error-induced interference, so the outage curves are close. As the transmit SNR increases, the desired signal and the error-induced interference scale together. The term $\gamma^{-1}$ in \eqref{eq:impaired_threshold} then becomes negligible, and the required channel gain approaches the positive threshold $T_2(0)\epsilon_2$ for $\epsilon_2>0$. There is therefore a nonzero probability that even the strongest port gain falls below this threshold, producing the outage floor in \eqref{eq:cee_outage_floor}. A larger $\epsilon_2$ raises the limiting threshold and hence the outage floor. For example, at $30$~dB, the OP is approximately $2\times10^{-4}$ for $\epsilon_2=0.02$. Across the impairment sweeps, the Monte Carlo markers generally follow the CDF-integral curves. At the lowest outage probabilities, a finite simulation records few outage events, so each event has a larger relative effect on the estimated probability.

\section{Conclusion}
\label{sec:conclusion}

This paper analyzed the outage performance of fixed-order downlink FAS--NOMA with spatially correlated Rayleigh ports. The jointly complex Gaussian channel model yielded an exact multidimensional integral for the CDF of the selected port gain. The outage threshold accounted for all SIC stages required by each user. Under ideal port selection and nonsingular channel covariance, the diversity order of user $k$ was $N_k$. The calibrated Gaussian copula reproduced the overall outage trends, with deviations at low outage probabilities.
Feasible residual SIC increased the channel gain required for decoding while preserving the ideal diversity order. Fixed port-selection CEEs or FBD reduced the diversity order to one because the selected port could be in a deep fade during data transmission even when another port had sufficient gain. A fixed nonzero data-phase CEE produced an outage floor by keeping the decoding threshold positive as the transmit SNR increased.
The CDF-integral predictions agreed closely with the Monte Carlo results over the range resolved by the simulations. For the configurations tested, spatial correlation increased outage, whereas expanding the port region or increasing the number of candidate ports reduced it. These results quantify the benefits of FAS geometry and show how port-selection errors and data-phase CEEs limit those benefits at high SNR.

\section*{Acknowledgment}
This work was supported by T\"UB\.ITAK (the Scientific and Technological
Research Council of T\"urkiye) through the 1002-A Short-Term Support Module
under Project No.~126E068. The authors thank T\"UB\.ITAK for its support.

\bibliographystyle{IEEEtran}

\bibliography{Ref}

@book{Goldsmith2005,
  author    = {A. Goldsmith},
  title     = {Wireless Communications},
  publisher = {Cambridge University Press},
  address   = {Cambridge, U.K.},
  year      = {2005}
}

@book{Rappaport2002,
  author    = {T. S. Rappaport},
  title     = {Wireless Communications: Principles and Practice},
  edition   = {2nd},
  publisher = {Prentice Hall},
  address   = {Upper Saddle River, NJ, USA},
  year      = {2002}
}

@article{Aldababsa2018NOMA,
  author  = {M. Aldababsa and M. Toka and S. G{\"o}k{\c{c}}eli and G. K. Kurt and O. Kucur},
  title   = {A Tutorial on Nonorthogonal Multiple Access for {5G} and Beyond},
  journal = {Wireless Communications and Mobile Computing},
  volume  = {2018},
  pages   = {9713450},
  year    = {2018}
}

@ARTICLE{Aldababsa2022Unified,
  author  = {M. Aldababsa and E. G{\"u}ven and M. A. Durmaz and C. G{\"o}ztepe and G. K. Kurt and O. Kucur},
  journal = {IEEE Transactions on Wireless Communications},
  title   = {Unified Performance Analysis of Antenna Selection Schemes for Cooperative {MIMO-NOMA} With Practical Impairments},
  year    = {2022},
  volume  = {21},
  number  = {6},
  pages   = {4364--4378},
  doi     = {10.1109/TWC.2021.3129307}
}

@ARTICLE{10678877,
  author={Rostami Ghadi, Farshad and Wong, Kai-Kit and Javier López-Martínez, F. and Chae, Chan-Byoung and Tong, Kin-Fai and Zhang, Yangyang},
  journal={IEEE Transactions on Wireless Communications}, 
  title={A Gaussian Copula Approach to the Performance Analysis of Fluid Antenna Systems}, 
  year={2024},
  volume={23},
  number={11},
  pages={17573-17585},
  doi={10.1109/TWC.2024.3454558}}

@ARTICLE{9267797,
  author={Xiang, Zhongwu and Tong, Xiaobing and Cai, Yueming},
  journal={China Communications}, 
  title={Secure transmission for NOMA systems with imperfect SIC}, 
  year={2020},
  volume={17},
  number={11},
  pages={67-78},
  doi={10.23919/JCC.2020.11.006}}

@ARTICLE{7842433,
  author={Ding, Zhiguo and Liu, Yuanwei and Choi, Jinho and Sun, Qi and Elkashlan, Maged and Chih-Lin, I. and Poor, H. Vincent},
  journal={IEEE Communications Magazine}, 
  title={Application of Non-Orthogonal Multiple Access in LTE and 5G Networks}, 
  year={2017},
  volume={55},
  number={2},
  pages={185-191},
  doi={10.1109/MCOM.2017.1500657CM}}

@ARTICLE{7676258,
  author={Islam, S. M. Riazul and Avazov, Nurilla and Dobre, Octavia A. and Kwak, Kyung-sup},
  journal={IEEE Communications Surveys \& Tutorials}, 
  title={Power-Domain Non-Orthogonal Multiple Access (NOMA) in 5G Systems: Potentials and Challenges}, 
  year={2017},
  volume={19},
  number={2},
  pages={721-742},
  doi={10.1109/COMST.2016.2621116}}

@ARTICLE{9264694,
  author={Wong, Kai-Kit and Shojaeifard, Arman and Tong, Kin-Fai and Zhang, Yangyang},
  journal={IEEE Transactions on Wireless Communications}, 
  title={Fluid Antenna Systems}, 
  year={2021},
  volume={20},
  number={3},
  pages={1950-1962},
  doi={10.1109/TWC.2020.3037595}}

@ARTICLE{9144301,
  author={Chowdhury, Mostafa Zaman and Shahjalal, Md. and Ahmed, Shakil and Jang, Yeong Min},
  journal={IEEE Open Journal of the Communications Society}, 
  title={6G Wireless Communication Systems: Applications, Requirements, Technologies, Challenges, and Research Directions}, 
  year={2020},
  volume={1},
  number={},
  pages={957-975},
  doi={10.1109/OJCOMS.2020.3010270}}

@ARTICLE{10130117,
  author={New, Wee Kiat and Wong, Kai-Kit and Xu, Hao and Tong, Kin-Fai and Chae, Chan-Byoung},
  journal={IEEE Transactions on Wireless Communications}, 
  title={Fluid Antenna System: New Insights on Outage Probability and Diversity Gain}, 
  year={2024},
  volume={23},
  number={1},
  pages={128-140},
  doi={10.1109/TWC.2023.3276245}}

@ARTICLE{9770295,
  author={Shojaeifard, Arman and Wong, Kai-Kit and Tong, Kin-Fai and Chu, Zhiyuan and Mourad, Alain and Haghighat, Afshin and Hemadeh, Ibrahim and Nguyen, Nhan Thanh and Tapio, Visa and Juntti, Markku},
  journal={Proceedings of the IEEE}, 
  title={MIMO Evolution Beyond 5G Through Reconfigurable Intelligent Surfaces and Fluid Antenna Systems}, 
  year={2022},
  volume={110},
  number={9},
  pages={1244-1265},
  doi={10.1109/JPROC.2022.3170247}}

@article{wong2022brucelee,
  author    = {K.-K. Wong and K.-F. Tong and Y. Shen and Y. Chen and Y. Zhang},
  title     = {Bruce Lee-inspired Fluid Antenna System: Six Research Topics and the Potentials for 6G},
  journal   = {Frontiers in Communications and Networks},
  volume    = {3},
  pages     = {5},
  month     = mar,
  year      = {2022}
}

@ARTICLE{2024FASNOMA,
  author={Zheng, Jianchao and Wu, Tuo and Lai, Xiazhi and Pan, Cunhua and Elkashlan, Maged and Wong, Kai-Kit},
  journal={IEEE Transactions on Vehicular Technology}, 
  title={FAS-Assisted NOMA Short-Packet Communication Systems}, 
  year={2024},
  volume={73},
  number={7},
  pages={10732-10737},
  doi={10.1109/TVT.2024.3363115}}

@INPROCEEDINGS{2025FASNOMA,
  author={Zhang, Zhanxi and Dou, Chenglong and Qian, Liping and Zhang, Haijun and Wu, Yuan},
  booktitle={2025 IEEE/CIC International Conference on Communications in China (ICCC)}, 
  title={Fluid Antenna Enabled Mobile Edge Computing via Wireless Powered NOMA: A Delay-Minimization Approach}, 
  year={2025},
  volume={},
  number={},
  pages={1-6},
  doi={10.1109/ICCC65529.2025.11148654}}

@ARTICLE{2024ASNOMA_10318134,
  author={New, Wee Kiat and Wong, Kai-Kit and Xu, Hao and Tong, Kin-Fai and Chae, Chan-Byoung and Zhang, Yangyang},
  journal={IEEE Communications Letters}, 
  title={Fluid Antenna System Enhancing Orthogonal and Non-Orthogonal Multiple Access}, 
  year={2024},
  volume={28},
  number={1},
  pages={218-222},
  doi={10.1109/LCOMM.2023.3333313}}

@ARTICLE{2025FASNOMA_11106811,
  author={Pakravan, Saeid and Ahmadzadeh, Mohsen and Zeng, Ming and Yang, Zhaohui and Hodtani, Ghosheh Abed and Chouinard, Jean-Yves and Pham, Quoc-Viet},
  journal={IEEE Transactions on Vehicular Technology}, 
  title={Fluid Antenna-Assisted Uplink NOMA Networks under Imperfect SIC}, 
  year={2025},
  volume={},
  number={},
  pages={1-6},
  doi={10.1109/TVT.2025.3594998}}

@INPROCEEDINGS{2023FASNOMA_10167904,
  author={Tlebaldiyeva, Leila and Arzykulov, Sultangali and Tsiftsis, Theodoros A. and Nauryzbayev, Galymzhan},
  booktitle={2023 International Balkan Conference on Communications and Networking (BalkanCom)}, 
  title={Full-Duplex Cooperative NOMA-based mmWave Networks with Fluid Antenna System (FAS) Receivers}, 
  year={2023},
  volume={},
  number={},
  pages={1-6},
  doi={10.1109/BalkanCom58402.2023.10167904}}

@ARTICLE{2026FASNOMA_11244222,
  author={Gao, Ying and Wu, Qingqing and Chen, Wen},
  journal={IEEE Transactions on Wireless Communications}, 
  title={Movable Antennas Enabled Wireless-Powered NOMA: Continuous and Discrete Positioning Designs}, 
  year={2026},
  volume={25},
  number={},
  pages={7132-7147},
  doi={10.1109/TWC.2025.3629352}}

@INPROCEEDINGS{2024FASNOMA_10770357,
  author={Ghadi, Farshad Rostami and Kaveh, Masoud and Wong, Kai-Kit and Jäntti, Riku and Yan, Zheng},
  booktitle={2024 20th International Conference on Wireless and Mobile Computing, Networking and Communications (WiMob)}, 
  title={On Performance of FAS-Aided Wireless Powered NOMA Communication Systems}, 
  year={2024},
  volume={},
  number={},
  pages={496-501},
  doi={10.1109/WiMob61911.2024.10770357}}

@INPROCEEDINGS{2025FASNOMA_11279952,
  author={Ho, Manh Cuong and That Tam Dinh, Ton and Do, Tung Son and Cho, Sungrae},
  booktitle={2025 30th Asia-Pacific Conference on Communications (APCC)}, 
  title={Proximal Policy Optimization for Latency Minimization in FL-Assisted Fluid Antenna Systems with MC-NOMA}, 
  year={2025},
  volume={},
  number={},
  pages={1-6},
  doi={10.23919/APCC64555.2025.11279952}}

\end{document}